%% file: main.tex
\documentclass[10pt,letterpaper]{article}
\usepackage[top=0.85in,left=2.75in,footskip=0.75in,marginparwidth=2in]{geometry}

\usepackage{iftex}
\ifPDFTeX
\usepackage[utf8]{inputenc}
\usepackage[T1]{fontenc}
\fi

\usepackage{amsmath,amssymb}
\usepackage{siunitx}
\usepackage{booktabs,tabularx,makecell}
\usepackage{float,comment}
\usepackage[nolist]{acronym}

\usepackage{cite}

\usepackage{nameref,hyperref}

\usepackage[right]{lineno}

\usepackage{microtype}
\ifPDFTeX
\DisableLigatures[f]{encoding = *, family = * }
\fi

\raggedright
\usepackage{changepage}

\usepackage[aboveskip=1pt,labelfont=bf,labelsep=period,singlelinecheck=off]{caption}

\makeatletter
\renewcommand{\@biblabel}[1]{\quad#1.}
\makeatother

\usepackage{lastpage,fancyhdr,graphicx}
\usepackage{epstopdf}
\fancyheadoffset[L]{2.25in}
\fancyfootoffset[L]{2.25in}

\usepackage{color}

\definecolor{Gray}{gray}{.25}

\usepackage{graphicx}

\usepackage{sidecap}

\usepackage{wrapfig}
\usepackage[pscoord]{eso-pic}
\usepackage[fulladjust]{marginnote}
\reversemarginpar

\graphicspath{{figures/}}
\hypersetup{hidelinks,
  pdftitle={Comparing Building Energy Modeling Approaches: Methods and Initial Results from Real-World Laboratory Buildings},
  pdfauthor={Haozhen Cheng et al.}}
\begin{document}
\begin{acronym}
    \acro{BEM}{Building Energy Model}
    \acro{BIM}{Building Information Modeling}
    \acro{MPC}{Model Predictive Control}
    \acro{MCBF}{Minimum Common Benchmarking Framework}
    \acro{LLEC}{Living Lab Energy Campus}
    \acro{GUI}{Graphical User Interface}
    \acro{UFH}{Underfloor Heating}
    \acro{FMU}{Functional Mock-up Unit}
    \acro{median RMSE}{Median Root Mean Square Error}
    \acro{OSM}{OpenStreetMap}
    \acro{ROM}{Reduced-Order Model}
    \acro{MLP}{Multilayer Perceptron}
\end{acronym}
\vspace*{0.35in}
\begin{flushleft}
{\Large\textbf{Progress Report: Comparing Building Energy Modeling Approaches from Real-World Laboratory Buildings}}\par
\bigskip
Haozhen Cheng\textsuperscript{1},
Kevin Waiz\textsuperscript{2,*},
Felix Langner\textsuperscript{1},
Erfan Tajalli-Ardekani\textsuperscript{1},
Karl-Heinz Häfele\textsuperscript{1},
Andreas Geiger\textsuperscript{1},
Jonas Schäfer\textsuperscript{4},
Nicolai Gölz\textsuperscript{5},
Patrik Schönfeldt\textsuperscript{3},
Maximilian Hillen\textsuperscript{2},
Sunke Schlüters\textsuperscript{3},
Thilo Hartleif\textsuperscript{3},
Luigi Spatafora\textsuperscript{1},
Simon Waczowicz\textsuperscript{1},
Kai Gehrke\textsuperscript{3},
Jacob Estevam Schmiedt\textsuperscript{2},
Jörg Matthes\textsuperscript{1},
Hüseyin K. Çakmak\textsuperscript{1},
Nadine Jacobs\textsuperscript{3},
Martin Vehse\textsuperscript{3},
Veit Hagenmeyer\textsuperscript{1}\par
\bigskip
\textbf{1} Institute for Automation and Applied Informatics, Karlsruhe Institute of Technology, Hermann-von-Helmholtz-Platz 1, 76344 Eggenstein-Leopoldshafen, Baden-Württemberg, Germany\\[0.4em]
\textbf{2} Institute of Solar Research, German Aerospace Center, Linder Höhe, 51147 Köln, Nordrhein-Westfalen, Germany\\[0.4em]
\textbf{3} Institute for Networked Energy Systems, German Aerospace Center, Linder Höhe, 51147 Köln, Nordrhein-Westfalen, Germany\\[0.4em]
\textbf{4} Forschungszentrum Jülich GmbH, Institute of Climate and Energy Systems, Energy Systems Engineering (ICE-1), Wilhelm-Johnen-Straße, 52425 Jülich, Nordrhein-Westfalen, Germany\\[0.4em]
\textbf{5} Forschungszentrum Jülich GmbH, Institute of Climate and Energy Systems, Jülich Systems Analysis (ICE-2), Wilhelm-Johnen-Straße, 52425 Jülich, Nordrhein-Westfalen, Germany\par
\bigskip
%* Corresponding author.
\end{flushleft}

\input{sections/00_abstract}

\section*{Highlights}
\begin{itemize}
\item Eight contributions connect room prediction, physical modeling, and optimization.
\item Three buildings provide a shared basis for temperature evaluation.
\item Available results quantify room errors, state updates, and weather effects.
\end{itemize}

\noindent\textbf{Keywords:} Building energy modeling; Progress report; White-box; Grey-box; Black-box; Experimental data; Real-world lab

%\linenumbers

\input{sections/01_introduction}
\input{sections/02_methodology_case_study_data}
\input{sections/03_methodology_modeling_approaches}

\input{sections/04_calibration_validation}
\input{sections/05_results}

\input{sections/06_discussion}
\input{sections/07_limitations_future_work}
\input{sections/08_conclusions}

\nolinenumbers
\bibliography{bibliography/references}
\bibliographystyle{abbrv-paper}

\end{document}

%% file: sections/00_abstract.tex
\section*{Abstract}
%% Text of abstract

    This progress report describes a joint building energy modeling (BEM) study based on measurements from three Living Lab Energy Campus (LLEC) buildings. It covers each research group's objective, data, methods, implementation, and current results. Indoor temperature is the common output, with Experiments 1 and 2 used for model development and Experiment 3 for testing. KIT SDM provides meteorological data for the project and evaluates how three weather datasets affect annual heating demand.
    KIT AMIP provides a third-order black-box subspace model for 21 rooms, with a mean room-temperature root-mean-square error (RMSE) of 0.082~K. The FZJ-ICE neural network study covers 24 rooms. Its exported multilayer perceptron gives mean room RMSE values of 0.215~K in continuous simulation and 0.124~K with measurement-based restarts every 12~h.
    For gray-box modeling, KIT AMIP provides three-state RC models for 21 rooms, with a mean room-temperature RMSE of 0.119~K. ETHOS.HiSim, developed by FZJ-ICE, provides annual archetype simulations and a building-level comparison using a 5R1C equivalent model.
    KIT ESA, KIT RPE, and DLR contribute workflows for detailed white-box model generation, explicit building services, multizone reduced-order simulation, and energy system optimization.
    The study provides a shared experimental basis for examining how model structure, weather inputs, spatial resolution, and state updates affect the results.

%%Graphical abstract

%% file: sections/01_introduction.tex
\section{Purpose and Scope}

    \ac{BEM}s describe how weather, heating, and building properties determine indoor conditions and energy use. The participating groups use these models for building design, thermal simulation, \ac{MPC}, household energy analysis, and energy system optimization. This study brings their methods together using measurements from the same three experimental buildings.

    White-box models derive heat balances and parameters from geometry, construction, and equipment information. Gray-box models retain a physical structure and estimate its parameters from measurements. Black-box models estimate the input--output relationship from data. The \ac{MCBF} of the presented report defines a common task: reproduce measured indoor temperature dynamics using shared weather and heating inputs. Two optional tasks address heating demand optimization and the return temperature of underfloor heating circuits. This progress report describes each group's models, data, implementation, and results. Numerical results use submitted time series and metric files; model descriptions also draw on specifications, workflow figures, and progress notes.

% \subsection{Contributions of this work}
% \begin{itemize}[leftmargin=*]
%   \item{Contribution 1}
%   \item{Contribution 2}
%   \item{Contribution 3}
% \end{itemize}

%% file: sections/02_methodology_case_study_data.tex
%\section{Case Study Data}
\section{Experimental basis}
\label{sec:case_study_data}

\begin{comment}
\begin{itemize}
    \item Brief description of the test building (location, type, heating system, occupancy). (1-2 sentences)
    \item Summary of the conducted experiments (constant supply temperature, heating curve, market price-based control).
    \item Overview of measured data (room temperatures, heat flows, weather parameters). (1-2 sentences)
\end{itemize}
\end{comment}

\subsection{Buildings and heating system}

\begin{comment}
\begin{itemize}
    \item single-family residential building located at the Living Lab Energy Campus, Karlsruhe, Germany.
    \item Building characteristics: EnEV 2016 standard, total floor area of 100 m², surface-to-volume ratio of 0.66, triple-glazed windows, 30° roof pitch. -> Picture of IFC and GML buidling model 
    \item Building geometry: two-story structure with detailed floor plan and side/front views available; zone-specific layout including living room, kitchen, bathroom, corridor, and bedrooms.
    \item Envelope construction: detailed layer composition of outer walls, roof, ground floor, and inner walls, including thickness, thermal conductivity, density, and heat capacity.
    \item HVAC system: brine/water heat pump with four geothermal boreholes (three U-probes, one spiral probe), underfloor heating system, no thermal storage, domestic hot water supplied separately.
    \item Sensor instrumentation: comprehensive set of sensors for indoor temperature (per room), heat flow (per heating circuit), ambient temperature, diffuse solar radiation, heat pump power consumption, primary and secondary heat flows, and brine temperatures (supply and return at multiple depths).
    \item Measurement points: room-specific temperature and heat flow sensors in living room, kitchen, bathroom, and corridor; geothermal monitoring at boreholes 1–4 with depth-resolved temperature logging.
\end{itemize}
\end{comment}

\begin{figure}[htbp]
        \centering
        \includegraphics[width=0.4\linewidth]{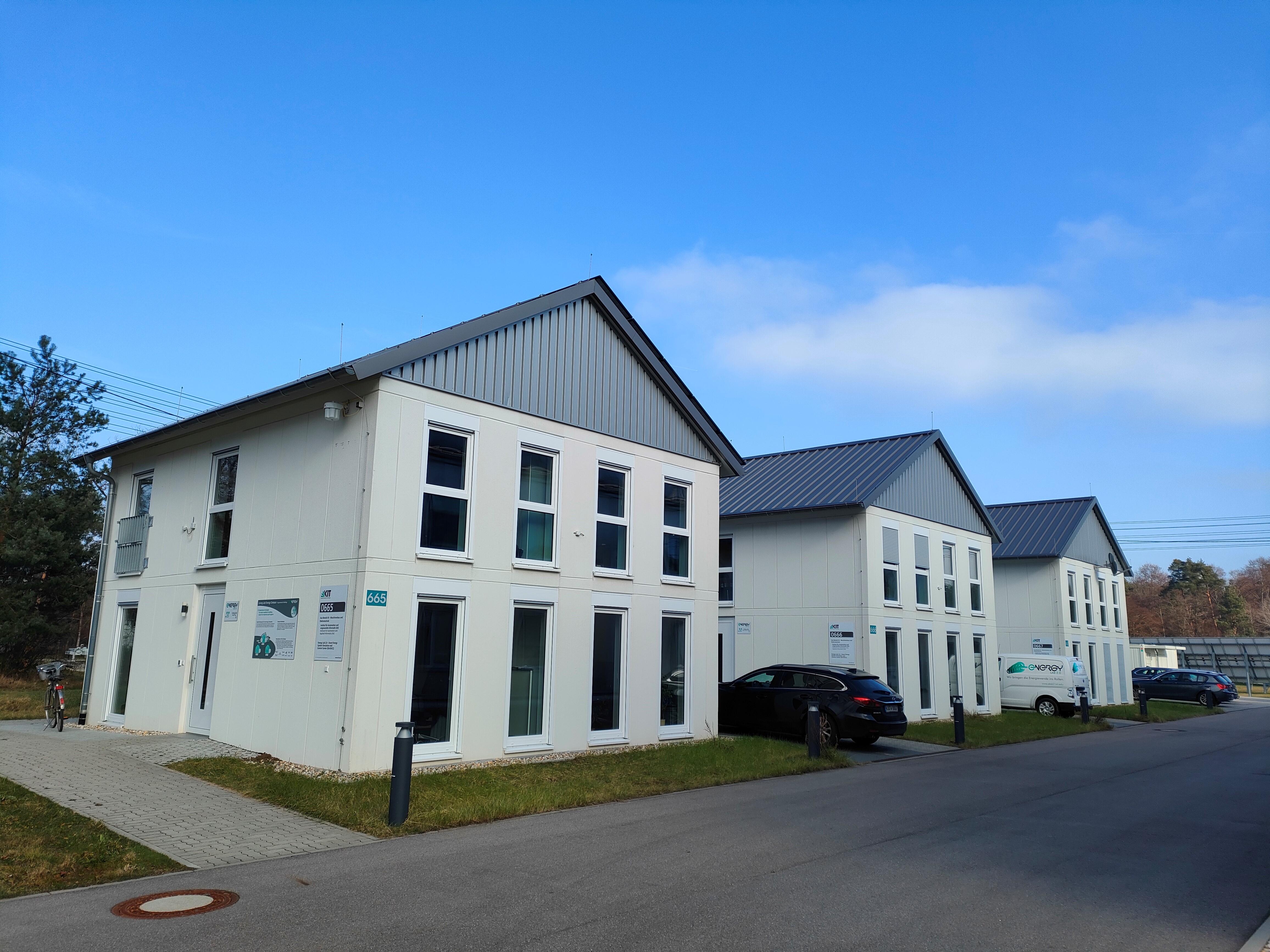}
        \caption{Living Lab~\cite{Wiegel2022} buildings on the KIT Campus North.}
        \label{fig:llec}
    \end{figure}

    The dataset~\cite{erfan2025} covers three residential experimental buildings at the \ac{LLEC}, KIT Campus North, Germany, as shown in~\autoref{fig:llec}. They have identical envelopes and are labeled B1, B2, and B3 in the measurement files. All three receive heat from the campus district heating network and distribute it through underfloor heating. The experiments evaluated heating demand response controllers; their procedures and results are reported in~\cite{LANGNER2025126666}.

    Each building has ten underfloor heating circuits: R1--R3, the bathroom, the kitchen, and the corridor have one each, while R4 and R5 have two each. Heat meters record the district heating supply and the heat supplied to each circuit. Indoor air temperatures are recorded in R1--R5, the bathroom B, the kitchen K, and the upper-floor corridor C2, giving 24 measurement locations across the three buildings. The current \ac{MCBF} uses Experiments 1--3. Windows and doors remain closed during these periods, with no additional heat gains from occupants or electrical equipment. Roller shutters were operated to keep solar gains as similar as possible across the buildings, and their states were recorded~\cite{LANGNER2025126666}.

%\subsection{Description of the data: Experimental Setup and Data Acquisition}
\subsection{Measurement data and experiment periods}
\begin{comment}
\begin{itemize}
  \item Data collection period: from Q4 2023 to Q2 2024.
  \item Four distinct experiments were conducted:
    \begin{itemize}
      \item Experiment 1 (13.12.23 – 03.01.24): constant supply temperature of 45~°C.
      \item Experiment 2 (22.01.24 – 05.02.24): supply temperature based on a predefined heating curve.
      \item Experiment 3 (12.02.24 – 26.02.24): heating curve with an offset based on the supply-return temperature difference.
      \item Experiment 4 (01.03.24 – 18.03.24): indoor temperature setpoints adjusted according to electricity spot market prices. (used or not?)
    \end{itemize}
  \item Time resolution: data logged at 1-minute intervals.
  \item Control actions: automated heating control via thermostatic valves; manual control by occupants over windows, roller shutters, and lighting.
  \item Boundary conditions: ambient temperature, solar radiation, occupancy schedule (6~a.m. to 6~p.m. on weekdays), and weather data.
  \item Data logging: all signals synchronized to a common time base (UTC, 1-minute resolution).
\end{itemize}
\end{comment}

    The five CSV files for each experiment~\cite{erfan2025} contain indoor temperatures and setpoints, heat flows, supply-water conditions, mixing-valve positions, opening and roller-shutter states, and meteorological data. The weather variables include outdoor temperature, solar radiation, humidity, pressure, wind speed, and wind direction. Table~\ref{tab:experiments} lists the periods and their use in this study. Experiments 1 and 2 are separate seven-day records; Experiment 3 is a three-day test in February 2025. Experiments 4 and 5 are available for later analyses.
    
    \begin{table}[h]
    \begin{adjustwidth}{-0.3in}{0in}
    \centering
        \caption{Experimental data available in the project.}
        \label{tab:experiments}
        \begin{tabularx}{\linewidth}{l l X}
            \toprule
            Experiment & Period & Role in the current work \\
            \midrule
            Exp1 & 22--28 Dec. 2024 & Model development \\
            Exp2 & 30 Dec. 2024--5 Jan. 2025 & Model development \\
            Exp3 & 14--16 Feb. 2025 & Common test period \\
            Exp4 & 10--12 Jan. 2025 & Additional record with opening disturbances \\
            Exp5 & 15--19 Jan. 2025 & Additional winter record \\
            \bottomrule
        \end{tabularx}
    \end{adjustwidth}
    \end{table}

    The original files have different sampling intervals. The submitted model outputs from KIT-AMIP and FZJ-ICE1 use a 15-min grid and UTC timestamps.

\subsection{Common tasks}

    The primary task is to reproduce indoor temperatures. The \ac{MCBF} accepts either measured room heating power or measured underfloor heating supply temperature and mass flow as heating inputs. Outdoor temperature, solar radiation, and room setpoints are shared boundary data. For models driven by measured heat input, the setpoint describes the experimental control condition.
    
    The model predicts room temperature from the weather, room heating input, initial state, and model parameters:
    \begin{equation}
        \widehat{T}_{j}(t)=\mathcal{M}_{j}\!\left(T_{\mathrm{amb}},q_{\mathrm{sol}},\dot Q_{\mathrm{h},j};x_{j,0},\theta_j\right),
    \end{equation}
    where $\mathcal{M}_{j}$ is the model for room $j$, $x_{j,0}$ is its initial state, and $\theta_j$ contains its fixed parameters. Models with explicit water circuits receive $T_{\mathrm{sup},j}$ and $\dot m_j$ and calculate $\dot Q_{\mathrm{h},j}$ within the circuit and floor. Measured indoor temperatures are used for calibration and for evaluating $\widehat{T}_{j}(t)$.
    
    For single-zone models, an area-weighted indoor temperature allows comparison with multizone models and measurements:
    \begin{equation}
        T_{\mathrm{building}}(t)=\frac{\sum_j A_j T_j(t)}{\sum_j A_j},
    \end{equation}
    using the same rooms and area weights for simulated and measured values. Multizone models retain individual room observations. Internal integration steps depend on the modeling framework, and the common reporting interval is 15~min.

    The optional tasks have separate outputs. Heating demand optimization calculates heating power and energy from weather, temperature requirements, and prices. Hydronic validation predicts return temperature from measured supply temperature and mass flow. Measured heating power is an input to the primary task and an evaluation reference when a model predicts heating power independently.

\begin{comment}

1. LLEC Datensätze

2. Informationsverfügbarkeit (L1–L3)
    L1: Minimalinputssätze -- Wetterdaten, Kalenderzeit
    L2: Gebäudestufe -- L1 + U-Werte + Raumsolltemperaturen + Wärmeleistung
    L3: Systemstufe -- L2 + Vorlauftemperatur + Massstrom + Controllersignale

    --> Black: L1/L2, Gray: L2/L3, White: L3
    
3. Ausgaben zu vergleichen und beurteilen:
    Raumtemperaturen
    Wärmeleistung/-bedarf

4. Zeitauflösung:
    Nur einheitlich halten bei Outputsauflösung: Datenausrichtung
    Modell intern: frei ausgewählt
    
5. Modellierungsmethoden (Black-Box): 
    einheitliche Datenpartitionierung (Training/Validierung/Test, nach Zeitraum)

6. Szenarien definitions
    A: ideal: konzentriert auf thermische Verhalten, z.B. Wärmeleistung ein, und Tzone aus
    B: systemgekoppelt (optional): Hydronik dynamisch

7. Bewertungsmatrix
    0: Thermisches/Ökonomisches Modell?
    A. Punkt-zu-Punkt Genauigkeit: RMSE/MAE/CVRMSE
    B. Energiekonsistenz: Wärmebedarf Abweichung
    C. Dynamisches Verhalten (optional): Spitzenlast, Rampe

Vorarbeit: 
1. Steckbriefe von Gray und black (je nach Modellierungsgruppe)
2. Welche modell soll verglichen: Thermisch oder ökonomisch?
3. Dokumente für einheitliches Rahmen umschicken, und bitte um Ausfüllen
4. Festlegen

\end{comment}

%% file: sections/03_methodology_modeling_approaches.tex
\section{Modeling Approaches}

\begin{comment}
\section{Modeling Approaches}
(***Keep a parallel structure***: each approach has model structure, assumptions, parameters, inputs/outputs, implementation...)
\end{comment}

\begin{comment}
\subsection{White-box modeling}
(Physics-based: e.g., Modelica/EnergyPlus/RC-network; explain states, zones, heat transfer, ventilation...)
\end{comment}

\subsection{KIT AMIP: paired gray-box and black-box room models}
\label{sec:amip}

    KIT AMIP developed two control-oriented models for application in \ac{MPC} for room temperature control. Both models are third-order room-temperature models: a physically structured 3R3C model (gray-box) and a data-driven subspace model (black-box). They use the same inputs: room heating power, outdoor temperature, and solar radiation. Each method covers R1--R5, B, and K in all three buildings, giving 21 room models. Upper-floor corridors are excluded because their heating power cannot be measured directly. Continuous signals are averaged over 900-s intervals, and remaining gaps are linearly interpolated. The two circuit heat flows in R4 and R5 are summed by room. Experiments 1 and 2 are kept as separate identification records. Evaluation uses Experiment 3 and MATLAB's \texttt{compare} function. The package contains native MAT results, standardized CSV time series, room-level metrics, figures, and identification and export scripts.

    \subsubsection{Gray-box RC models}

        The gray-box model has three temperature states: room air, building thermal mass, and the underfloor heating system. Three thermal resistances connect the air to the mass, the outdoors, and the heating system. A fitted solar gain coefficient maps measured irradiance to room heat gain. For room $j$,
    
        \begin{subequations}
            \begin{align}
            C_{\mathrm{a},j}\frac{\mathrm dT_{\mathrm{a},j}}{\mathrm dt}
            &=\frac{T_{\mathrm{m},j}-T_{\mathrm{a},j}}{R_{\mathrm{am},j}}
            +\frac{T_{\mathrm{amb}}-T_{\mathrm{a},j}}{R_{\mathrm{ao},j}}
            +\frac{T_{\mathrm{h},j}-T_{\mathrm{a},j}}{R_{\mathrm{ah},j}}
            +g_j q_{\mathrm{sol}}\label{eq:ode_indoor_air},\\
            C_{\mathrm{m},j}\frac{\mathrm dT_{\mathrm{m},j}}{\mathrm dt}
            &=\frac{T_{\mathrm{a},j}-T_{\mathrm{m},j}}{R_{\mathrm{am},j}},\\
            C_{\mathrm{h},j}\frac{\mathrm dT_{\mathrm{h},j}}{\mathrm dt}
            &=\frac{T_{\mathrm{a},j}-T_{\mathrm{h},j}}{R_{\mathrm{ah},j}}+\dot Q_{\mathrm{h},j}.
            \end{align}
        \end{subequations}
    
        The separate mass and floor capacitances $C_\mathrm{m}$ and $C_\mathrm{h}$ represent their thermal inertia. The three resistances, three capacitances, solar coefficient, and initial states are estimated from Experiments 1 and 2 by minimizing temperature prediction error. The implementation uses MATLAB's System Identification Toolbox and a custom gray-box model class.
        
\begin{figure}[htbp]
            \centering
            \includegraphics[width=0.70\linewidth]{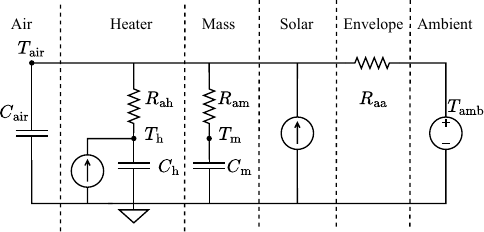}
            \caption{Three-state RC network used by KIT AMIP to represent room air, building thermal mass, and underfloor heating storage~\cite{bacher_identifying_2011}.}
            \label{fig:3R3C_equivalent_network}
        \end{figure}

        In Eq.~\eqref{eq:ode_indoor_air}, $g_j$ accounts for room-specific window geometry. The underfloor heating system supplies $\dot{Q}_\mathrm{h}$ to the floor. The equivalent network is shown in~\autoref{fig:3R3C_equivalent_network}, with model variables listed in~\autoref{tab: 3R3C_input_output}.
    
        \begin{table}[h]    
        \centering
            \caption{Inputs and outputs of the 3R3C model for each room $j$.}
            \begin{tabularx}{\linewidth}{XXXX}
                \toprule
                \textbf{Variable} & \textbf{Description} & \textbf{Type} & \textbf{SI unit}\\
                \midrule
                $\dot{Q}_\text{sol}$ & Solar radiation & Disturbance &\SI{}{\watt \per \metre \squared} \\
                 $T_\text{amb}$ &  Ambient air temp. & Disturbance &\SI{}{\kelvin}  \\
                $\dot{Q}_{\text{h},j}$ &  Heat flow & Controlled variable&\SI{}{\watt} \\
                $T_{\text{air},j}$  &  Room air temp. & Model output& \SI{}{\kelvin}  \\
                \bottomrule 
            \end{tabularx}
            \label{tab: 3R3C_input_output}
        \end{table}

    \subsubsection{Black-box subspace model for MPC}

\begin{figure}[H]
                \centering
            \includegraphics[width=0.8\linewidth]{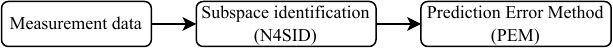}
                \caption{Process to identify the subspace model.}
        \label{fig:subspace_ID_process}
            \end{figure}

        Subspace methods identify linear black-box models from data for applications such as building temperature control with MPC~\cite{KNUDSEN2021117227}. Here, each room model has the discrete state-space form:
        \begin{equation}
        x_{j,k+1}=A_jx_{j,k}+B_ju_{j,k},\qquad
        \widehat T_{j,k}=C_jx_{j,k}+D_ju_{j,k}.
        \end{equation}
        The two-stage identification procedure is shown in~\autoref{fig:subspace_ID_process}. Subspace identification gives an initial parameter estimate, which the Prediction Error Method (PEM) then refines. This sequence is recommended~\cite{KNUDSEN2021117227, ljung1998system} because PEM usually gives better identification results but is more prone to local minima~\cite{KNUDSEN2021117227}.\footnote{The MATLAB commands \textit{n4sid} and \textit{pem} are applied to carry out the identification process.}

        Two to three states per output are recommended for subspace models~\cite{PRIVARA20138}, although identification can also estimate the model order. Here, each room has one indoor temperature output and a third-order model. The algorithms are described in~\cite{ljung1998system}.

    The pair allows physically structured and data-driven dynamics to be compared with the same state dimension and selected inputs. Experiment 3 results are given in the ``\nameref{sec:results}'' section.

\subsection{FZJ ICE-1: neural network temperature prediction}
\label{sec:nn}

    FZJ ICE-1 studies multi-step (12-h) autoregressive room-temperature prediction for MPC with neural networks, which require little manual physical parameterization, and examines whether a calibrated RC model improves neural networks as a regularizer or as a source of synthetic training data. It compares a multilayer perceptron (MLP), a long short-term memory network (LSTM), and an MLP regularized by a calibrated RC model across all 24 measurement locations, including the three C2 corridors. The implementation uses Python, PyTorch, Optuna, NumPy, and pandas. Data are resampled to 15~min: continuous signals are averaged, opening states are carried forward, and the remaining gaps, which occur only at experiment boundaries, are forward- and backward-filled. Heating power is summed over each room's circuits; the C2 corridors have no heating circuit, so their models receive no heating input. Input normalization uses training-window statistics. Inputs were chosen in a one-factor-at-a-time ablation on held-out blocks of Experiments 1 and 2. Each room model uses its own lagged measured temperature, outdoor temperature, solar radiation, the summed heating power of its circuits, and its roller-shutter states.
    
    One network is trained per room. Each network receives six historical steps (1.5~h), predicts the temperature change per step, and is trained for a differentiable autoregressive rollout of 48 steps (12~h) in which only its own temperature prediction is fed back and other inputs are measured values. The loss is the mean squared error over the rollout; training stops early on the validation 12-h rollout RMSE and keeps the best-validation checkpoint. Each of Experiments 1 and 2 is cut into four contiguous blocks; fold $k$ validates on block $k$ of both experiments and trains on the remaining blocks. Training samples whose 54-step footprint (six input and 48 rollout steps) overlaps a validation block are discarded to prevent data leakage. Optuna (TPE, 156 trials) searched the network type (MLP, LSTM, GRU), architecture, optimizer settings, the RC regularization (on/off, weight), and RC-simulated data augmentation. Each trial was scored on rooms B1\_R5 and B3\_R5, the only rooms with a change of operating regime, and two folds; the five best trials were re-trained with three new seeds on all four folds. One shared configuration is applied to all 24 rooms. The final study compares three selected configurations across 24 rooms, with ten runs per room and configuration, giving 720 reported training runs. The local package contains 240 MLP checkpoints, their configurations and histories, and summary results for all three configurations. Run indices determine the validation fold through \texttt{fold = seed mod 4}.
    
    The selected MLP has three hidden layers of width 128 with SiLU activation and is trained with Adam and gradient-norm clipping. The physics-regularized variant adds a penalty from an RC teacher model and uses its own selected architecture and optimization settings. The teacher is a two-state RC model (room air and heating system) selected from six structures, discretized exactly (zero-order hold) and fitted per room and fold on the training blocks by minimizing the 12-h open-loop error. Its frozen simulated trajectory enters the loss as
    \begin{equation}
    \mathcal{L} = \mathrm{MSE}(\hat T, T) + \lambda\,\mathrm{MSE}(\hat T, T^{\mathrm{RC}}) \text{ with } \lambda = 0.12
    \end{equation}
    The comparison therefore evaluates the complete training configurations.
    
    The MLP has two exported prediction modes. Continuous simulation starts with six measured temperature samples and then feeds back its predictions. The 12-h mode restarts from measured temperature history at 12-h intervals. Both use recorded external driving signals. Since the networks were trained on 12-h rollouts, the continuous simulation may extend well beyond the training horizon. Comparing them shows the effect of measurement updates on prediction error in the submitted application.
    
\subsection{FZJ ICE-2: ETHOS.HiSim archetype simulation}
\label{sec:hisim}
    FZJ ICE-2 uses ETHOS.HiSim to simulate buildings within a modular household energy system~\cite{pflugradtETHOSHiSimHouseInfrastructure}. Its building component has an enhanced single-zone 5R1C structure with thermal properties from TABULA archetypes~\cite{jayathissaOptimisingBuildingNet2017b,teamTypologyApproachBuilding2012}. It generates temperature, heat-demand, and system-operation profiles from a compact description of the building and its equipment.
    
    For the LLEC study, JSON configurations define a conditioned area of 100~m$^2$, district heating, and underfloor heat distribution. The setup excludes occupants, other internal gains, photovoltaics, and a water storage tank. It uses Mannheim weather and an internal heating controller. The local simulations cover 2025 with a 60-s step. Three TABULA variants are provided for B1, with building codes ending in \texttt{.001}, \texttt{.011}, and \texttt{.021}.
    
    After the archetype and energy system components are selected, HiSim connects the components and iterates their calculations within each time step until convergence. Postprocessing exports time series, energy balances, and performance indicators. A separate Python script compares single-zone temperature with area-weighted measurements for Experiment 3. Three B1 metric files are available, one per archetype variant.

\subsection{KIT ESA: RoomFlexLib and the JanusBM workflow}
\label{sec:esa}

    KIT ESA develops a topology-based workflow for generating multizone physical building models. RoomFlex describes zones, directional faces, adjacent spaces, construction properties, openings, and heating circuits. RoomFlexLib provides the Modelica components, and JanusBM connects model generation, simulation, and parameter calibration~\cite{cheng2026}. The workflow keeps the building description consistent when zoning, envelope detail, or the heating-system representation changes.
    
\begin{figure}[htbp]
\begin{adjustwidth}{-1.5in}{0in}
\centering
    \includegraphics[width=0.94\linewidth]{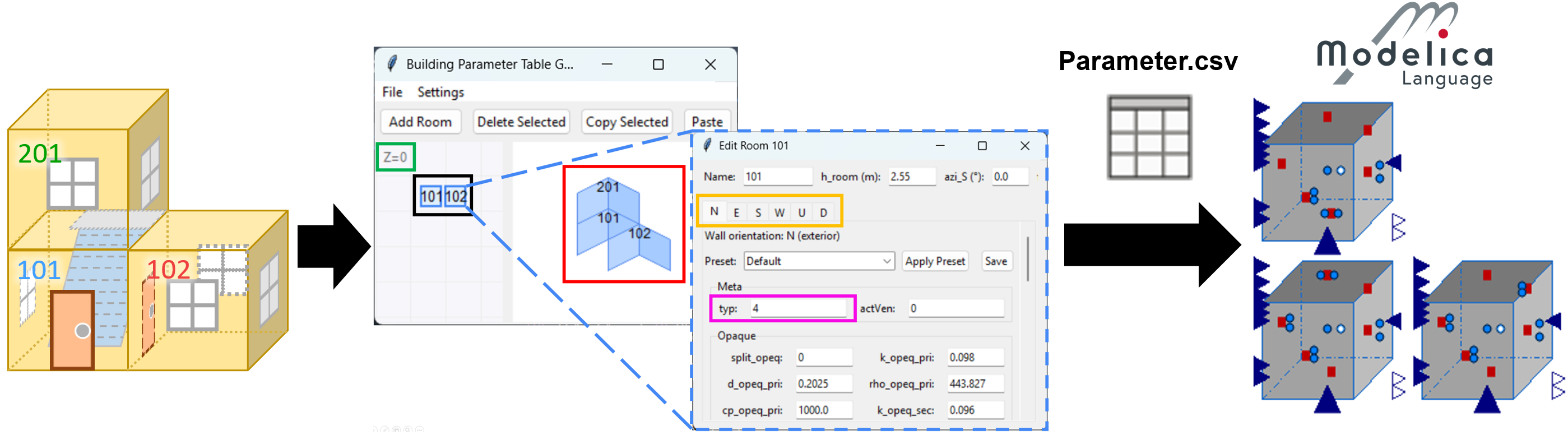}
    \caption{KIT ESA workflow: building layout, topology and face-level parameter definition, and generation of a multizone Modelica model.}
    \label{fig:roomflex}
\end{adjustwidth}
\end{figure}

    Floor plans and building information are translated into a face-level parameter table. Shared internal faces define heat exchange between neighboring zones. Opaque layers, windows, shading, floor storage, and water circuits link weather and heat supply to indoor temperature. Figure~\ref{fig:roomflex} shows the steps from building layout to a generated Modelica model.
    
    The progress note dated 26 October 2026 reports a complete native simulation and measured-data comparison for B1 Experiment 1 with ten zones. Inputs include measured weather, 38 opening-state channels, and supply temperature and mass flow for ten underfloor circuits.

\subsection{KIT SDM: KITModelViewer and EnergyPlus building study}
\label{sec:sdm}
    
\begin{figure}[h]
        \centering
        \includegraphics[width=\linewidth]{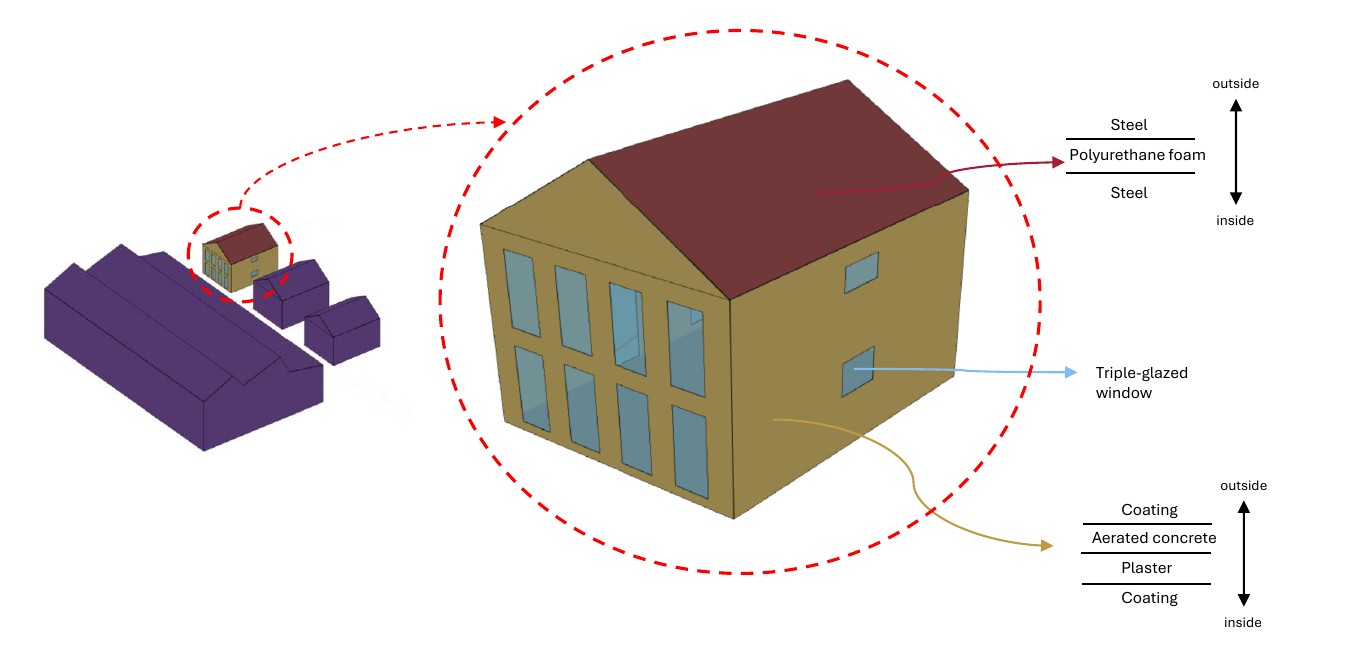}
        \caption{Schematic 3D building view and surrounding shadow-casting objects.}
        \label{fig:LLEC_B1}
    \end{figure}

    KIT SDM uses KITModelViewer to generate EnergyPlus inputs from a building's 3D spatial data. The georeferenced geometry defines shape and location; building function and construction data define occupancy patterns and thermal properties, using DIN~18599 profiles and TABULA construction data. The tool can create single-zone models from geographic data or more detailed zoning from \ac{BIM}. The LLEC model in Figure~\ref{fig:LLEC_B1} supports building demand calculations and explicit heating, ventilation, and air-conditioning (HVAC) analysis, with applications in planning, heating and cooling demand estimation, and renovation studies.

    For the weather comparison, geometry and building assumptions are fixed. Three EPW files represent the KIT Building~445 station (Campus North) in 2024, DWD Rheinstetten station~4177 in 2024, and a DWD test reference year. The method uses EnergyPlus ideal load air system to calculate zone heat balances and compares annual heating, cooling, and gain/loss totals. The submitted presentation reports annual heating demands of 5881.9, 5870.5, and 6654.5~kWh for the three weather files, respectively. Occupancy, lighting, and equipment gains are the same across runs. This uncalibrated workflow compares weather inputs for a fixed building model.

\subsection{DLR: TEASER--AixLib multizone reduced-order model (ROM)}
\label{sec:rom}

\begin{figure}[htbp]
\begin{adjustwidth}{-1.5in}{0in}
\centering
    \includegraphics[width=0.94\linewidth]{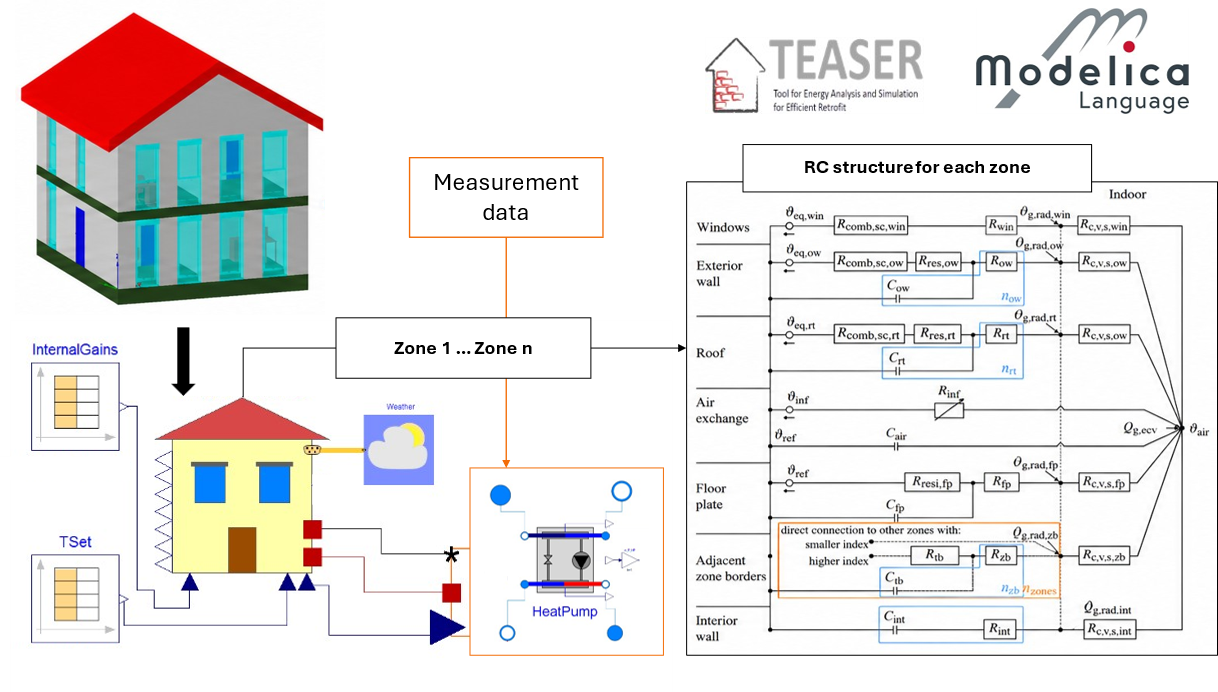}
    \caption{DLR workflow and five-element multizone reduced-order model using TEASER and AixLib.}
    \label{fig:rom}
\end{adjustwidth}
\end{figure}

    DLR contributes a physical multizone \ac{ROM} generated through TEASER and AixLib~\cite{Remmen2018TEASER,Mueller2016AixLib}, with one thermal zone per room. Geometry, construction layers, and material properties parameterize the thermal network. Five-element structures represent envelope and internal storage branches and heat transfer through interzonal walls, floors, and ceilings~\cite{Groesdonk2023Interzonal}. Room-level building information is used to create the TEASER representation and export an AixLib-compatible Modelica model. Window area and orientation determine solar gains, while interzonal elements connect neighboring rooms. Figure~\ref{fig:rom} shows the workflow and model structure.
    
    The documented system extension couples a ground-source heat pump, primary and secondary circuits, pumps, valves, heating elements, and room controllers to the thermal model. It links heat generation and distribution to room dynamics. For replay of the experiments in the ``\nameref{sec:case_study_data}'' section, the supply boundary must match campus district heating and measured heat supply. The current contribution describes physical parameterization and system coupling; the next result is an Experiment 3 temperature export.

\subsection{DLR: oemof building and energy system optimization}
\label{sec:oemof}

    The DLR oemof contribution addresses heating demand and energy system optimization. It integrates a single-zone 5R1C thermal model based on the ISO~13790 structure into \texttt{oemof.solph}~\cite{DINENISO13790,Hillen2024Integration}. TABULA supplies building properties from descriptors such as building type, construction period, location, and refurbishment state~\cite{Loga2010TABULA,Loga2013TABULA}.
    
    The workflow selects the building archetype, creates the thermal component, and connects it to an energy system represented by buses, components, and directed energy flows. \texttt{oemof.solph} translates this structure into a Pyomo optimization model for an external solver~\cite{Krien2020}. The model determines heat supply and indoor temperature within comfort constraints under a specified cost or emissions objective.
    
    The current contribution describes the formulation and implementation for the supplementary MCBF heating-demand task. Weather, temperature requirements, and prices determine an optimized heating schedule and total energy use. The next result is an LLEC case documenting its objective, temperature constraints, heating schedule, and energy totals.

%% file: sections/04_calibration_validation.tex
\section{Calibration and evaluation workflow}
\label{sec:evaluation}

\begin{comment}
\subsection{Calibration strategy}
(Describe which parameters are tuned (white/gray), training (black), and constraints/prior knowledge...)

\subsection{Train/test split and protocols}
(Define time windows, cross-validation (if any), and leakage avoidance...)
\subsubsection{Gray/Black-box models for MPC application}

\subsection{Evaluation metrics}
(RMSE, MAE, NMBE, CVRMSE, peak error, dynamic response..)

\end{comment}

\subsection{Model development and test application}
    
    Experiments 1 and 2 are used for model development and Experiment 3 for testing. KIT AMIP estimates physical parameters or state-space matrices from the two development records. The FZJ ICE-1 neural network study also uses internal temporal validation folds to select hyperparameters and runs. FZJ ICE-2 uses archetype parameters in HiSim, while the physical modeling workflows derive geometry and construction properties from building information.

    The models differ in initialization and in their use of measured indoor temperatures. For 3R3C and subspace models, MATLAB's compare function estimates initial states from the supplied measurements. The MLP initializes its temperature history with the first six measured time steps. Continuous simulation then feeds back predicted temperatures; the 12-h mode refreshes the history with recent measurements every 12 hours before predicting the next 12 hours. Parameters remain fixed in both modes. The next common evaluation will standardize the available initialization history and document each procedure.

\subsection{Time-series calculation}

    Temperature statistics in the ``\nameref{sec:results}'' section are recalculated from four standardized CSV files: KIT AMIP's 3R3C and subspace outputs, and the MLP's continuous and 12-h outputs. All valid measured--modeled pairs are retained within each submitted experiment and room, using the time range and predictions in each export. AMIP supplies 288 values per room in Experiment 3. The neural network file has a six-step initialization prefix and an additional midnight endpoint; only finite modeled values enter the calculation.

    Errors are calculated for each room and then aggregated. With $e_{j,k}=\widehat T_{j,k}-T_{j,k}$ and $n_j$ valid pairs in room $j$,
    \begin{align}
    \mathrm{RMSE}_j &= \sqrt{\frac{1}{n_j}\sum_k e_{j,k}^2}, &
    \mathrm{MAE}_j &= \frac{1}{n_j}\sum_k |e_{j,k}|,\\
    \mathrm{MBE}_j &= \frac{1}{n_j}\sum_k e_{j,k}, &
    E_{\mathrm{peak},j} &= \max_k |e_{j,k}|.
    \end{align}
    Positive MBE denotes a modeled temperature above the measurement. Temperature errors are expressed in kelvin, numerically equal to differences in degrees Celsius. The mean room RMSE weights each room equally,
    \begin{equation}
    \overline{\mathrm{RMSE}}_{\mathrm{room}}=\frac{1}{J}\sum_{j=1}^{J}\mathrm{RMSE}_j,
    \end{equation}
    while pooled RMSE combines all valid squared residuals before taking the square root,
    \begin{equation}
    \mathrm{RMSE}_{\mathrm{pooled}}=
    \sqrt{\frac{\sum_j\sum_k e_{j,k}^2}{\sum_j n_j}}.
    \end{equation}
    The median room RMSE gives the center of the room distribution. Comparing it with the mean room and pooled RMSE shows how high-error rooms affect the summaries. RMSE and MAE follow the submitted result template; its MAE label replaces the MCBF draft's \texttt{MAS} entry.
    
    The neural network study's architecture comparison uses a separate statistic: 12-h rollout errors are averaged over forecast origins, runs, and rooms. HiSim additionally reports errors after hourly and half-day temperature aggregation.

%% file: sections/05_results.tex
\section{Available results}
\label{sec:results}

\subsection{Overview of the current contributions}
    Room-level temperature series are available for the AMIP models and the selected MLP. HiSim provides building-level comparison metrics and annual simulations, and KIT SDM provides annual weather sensitivity results. The other physical modeling contributions document model structures, generation workflows, and planned simulations (Table~\ref{tab:progress}).

    \begin{table}[htbp]
\begin{adjustwidth}{-1.5in}{0in}
\centering
    \small
    \caption{Current contributions represented in the paper project.}
    \label{tab:progress}
    \begin{tabularx}{\linewidth}{>{\raggedright\arraybackslash}p{0.16\linewidth} >{\raggedright\arraybackslash}p{0.25\linewidth} >{\raggedright\arraybackslash}X}
    \toprule
    Group & Method and purpose & Available output \\
    \midrule
    KIT AMIP & 3R3C and subspace; room prediction & 21 rooms, Exp1--3 time series, metrics, native results, and scripts \\
    FZJ ICE-1 & MLP, LSTM, RC-regularized MLP; forecasting & 24-room study summaries; continuous and 12-h MLP exports; 240 MLP checkpoints \\
    FZJ ICE-2 & HiSim 5R1C; household simulation & Three B1 archetype simulations and building-level comparison metrics \\
    KIT ESA & RoomFlexLib/JanusBM; physical model generation & Ten-zone B1 Exp1 simulation and audit reported in the progress note; workflow figures \\
    KIT SDM & KITModelViewer/EnergyPlus & Envelope and HVAC, model specification, heat balances, building and HVAC schematics; weather files and annual energy comparison \\
    DLR ROM & TEASER/AixLib; multizone dynamics & Physical parameterization and system-coupling workflow \\
    DLR oemof & 5R1C; energy optimization & Building-component formulation and optimization workflow \\
    \bottomrule
    \end{tabularx}
\end{adjustwidth}
\end{table}

\subsection{AMIP temperature reproduction}
\input{tables/temperature_summary}
    For the 21 AMIP rooms in Experiment 3, the 3R3C model has a mean room RMSE of 0.119~K and the subspace model 0.082~K (Table~\ref{tab:temperature_results}). The room medians are both approximately 0.066~K. Their pooled errors differ more strongly, at 0.187 and 0.095~K, because larger room errors contribute quadratically to this statistic.
    
\begin{figure}[htbp]
\begin{adjustwidth}{-1.5in}{0in}
\centering
    \includegraphics[width=\linewidth]{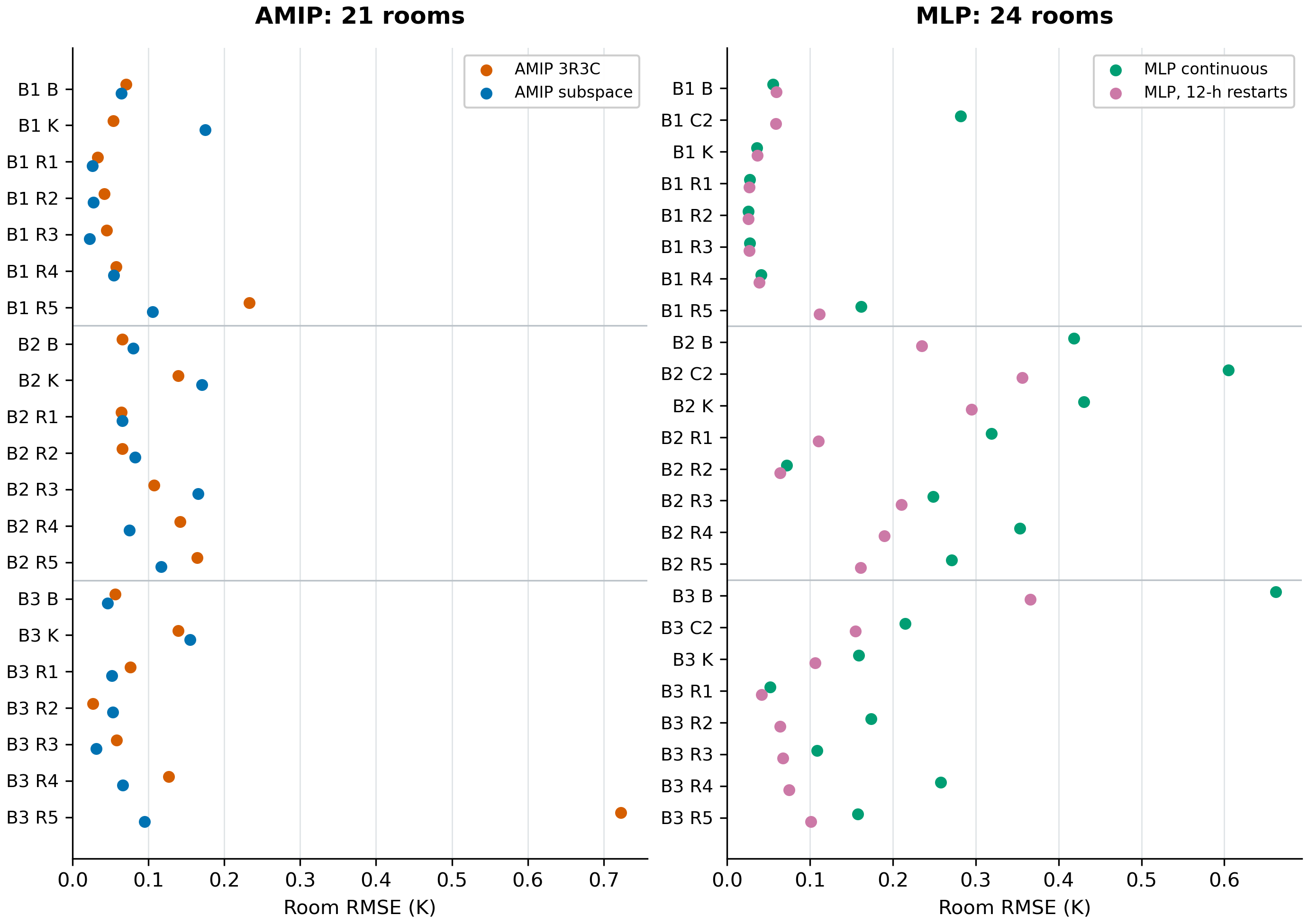}
    \caption{Experiment 3 RMSE by room from the submitted exports. Left: paired AMIP models on 21 rooms. Right: continuous and 12-h restarted MLP applications on 24 rooms. Each panel retains its group's evaluation procedure.}
    \label{fig:room_errors}
\end{adjustwidth}
\end{figure}

\begin{figure}[htbp]
\begin{adjustwidth}{-1.5in}{0in}
\centering
    \includegraphics[width=\linewidth]{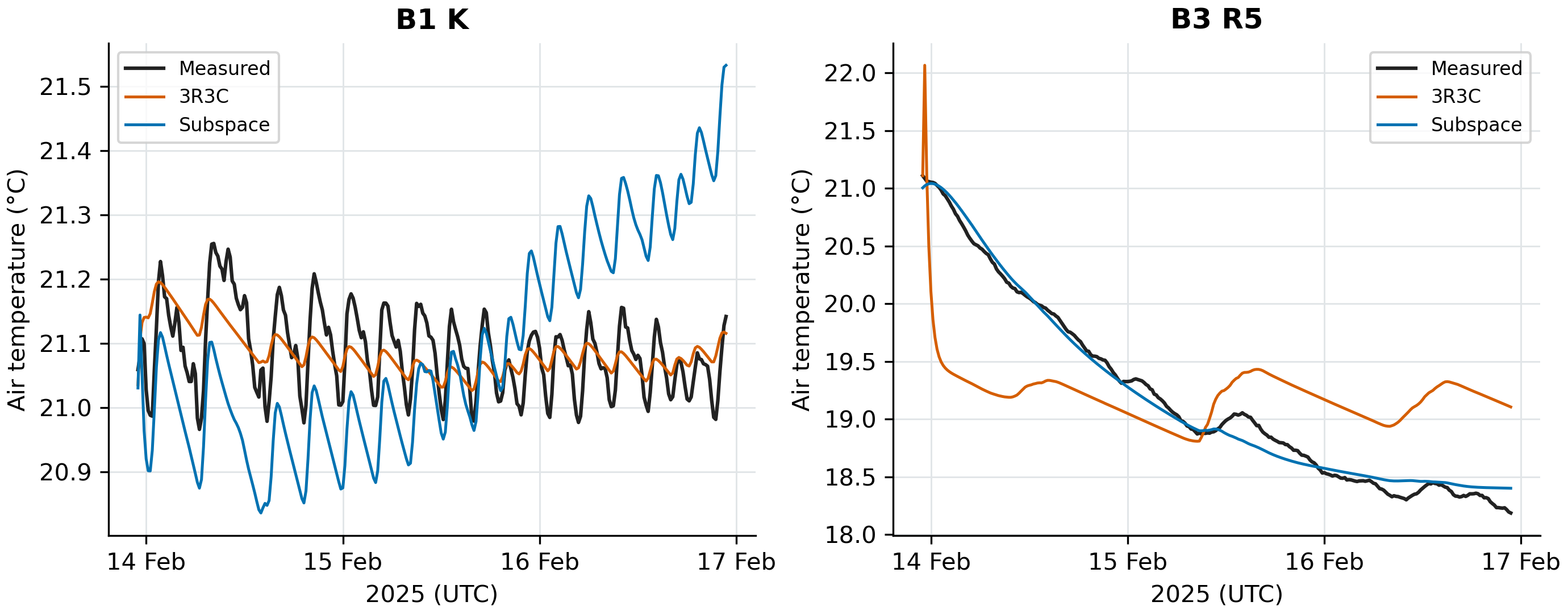}
    \caption{Measured and modeled Experiment 3 temperatures for two AMIP rooms with contrasting model performance. Time is shown in UTC.}
    \label{fig:temperature_examples}
\end{adjustwidth}
\end{figure}

    The subspace model has lower RMSE in 13 of 21 rooms, and 3R3C in eight. In B1\_K, RMSE is 0.054~K for 3R3C and 0.175~K for subspace; in B3\_R5, the values are 0.723 and 0.095~K. Figure~\ref{fig:room_errors} gives the full room distribution, and Figure~\ref{fig:temperature_examples} shows these two temperature trajectories.

\subsection{Neural network prediction and state updates}

    The selected MLP gives a mean room RMSE of 0.215~K across 24 rooms in continuous simulation and 0.124~K with 12-h restarts, a reduction of approximately 42\%. Median room errors are 0.168 and 0.088~K. Without the three C2 corridors, i.e.\ on the 21 rooms evaluated by AMIP, the mean room RMSE is 0.193 and 0.115~K; the C2 corridors alone reach 0.22--0.61~K in continuous simulation. Holding the last measured temperature (persistence) gives a mean room RMSE of 0.501~K over the test period and 0.245~K with 12-h restarts; with restarts, the MLP is worse than persistence only in B2\_C2, B3\_B, and B3\_C2. Refreshing the model's temperature history with measurements reduces accumulated prediction error, with the effect varying by room (Figure~\ref{fig:room_errors}). In continuous simulation, the MLP is biased warm during the Experiment 3 cool-down (mean room MBE $+0.15$~K, positive in 19 of 24 rooms). In seven rooms, Experiment 3 temperatures fall below the range of Experiments 1 and 2; B3\_B, the room furthest below it (0.68~K), also has the largest error (0.66~K).
    
    The architecture study reports mean Experiment 3 12-h rollout RMSE values of 0.1333~K for the MLP, 0.1400~K for the LSTM, and 0.1562~K for the RC-regularized MLP. These values average 12-h rollouts started every 30~min in Experiment 3 over ten runs and 24 rooms, whereas the 12-h mode in Table~\ref{tab:temperature_results} starts every 12~h and uses one run per room. The MLP has the lowest mean validation error in the architecture summary and is used for the standardized exports. The regularized model has a larger mean error, but its architecture and training settings also differ, so the comparison applies to the complete configurations.

    Pre-studies on held-out blocks of Experiments 1 and 2 support the design choices in the ``\nameref{sec:nn}'' section. Adding humidity, wind, and pressure ($+0.08$~K) or the signals of all rooms ($+0.10$~K) increased the 12-h rollout RMSE of the LSTM in all 12 room--fold combinations, whereas setpoints, mixing-valve signals, building-level inputs, separate heating circuits, and longer look-back windows gave no resolvable change. Leave-one-experiment-out validation gave 0.10~K higher errors than blocked validation. The RC teacher alone improves only slightly over persistence at 12~h (skill $+0.07$ and $+0.18$ in B1\_R5 and B3\_R5). In the hyperparameter search, RC regularization and RC-simulated augmentation did not improve the validation score with medians of 0.113 and 0.127 respectively compared to 0.080~K.

\subsection{HiSim building-level simulation}
    The three B1 archetype variants each produce an RMSE of approximately 0.876~K and an MAE of approximately 0.852~K in the submitted Experiment 3 comparison. For the variant ending in \texttt{.001}, the reported hourly and half-day RMSE values are 0.873 and 0.844~K, respectively. The three variants give nearly identical temperature-error summaries under the implemented scenario.
    
    The comparison uses a 100-m$^2$ archetype with Mannheim weather, district heating, underfloor heat distribution, and its own controller. Single-zone temperature is compared with an area-weighted measurement, so the errors describe the combined building and heating-system setup. The room-level AMIP and MLP applications use measured heat input.

\subsection{KIT SDM annual weather comparison}
    \begin{table}[htbp]
    \centering
    \caption{Annual EnergyPlus demands reported by KIT SDM for the same single-zone building and three weather inputs.}
    \label{tab:weather_results}
    \begin{tabularx}{\linewidth}{X r r}
    \toprule
    Weather input & Heating (kWh) & Cooling (kWh) \\
    \midrule
    KIT Building 445, 2024 & 5881.9 & 4222.9 \\
    DWD Rheinstetten 4177, 2024 & 5870.5 & 4358.9 \\
    DWD test reference year & 6654.5 & 3917.0 \\
    \bottomrule
    \end{tabularx}
    \end{table}

    Annual heating demand ranges from 5881.9 to 6654.5~kWh (Table~\ref{tab:weather_results}), a spread of 772.5~kWh or approximately 13\% of the lowest result. Cooling demand ranges from 3917.0 to 4358.9~kWh. The building representation and usage gains are fixed, so these differences show the effect of weather-file selection and support using a common weather input for the transient comparison.
    
\subsection{Physical model implementation progress}
    KIT ESA's latest note records a ten-zone B1 Experiment 1 run, comparison with measurements, and water-side checks before parameter optimization. KIT SDM documents the LLEC EnergyPlus representation and the separation of envelope and equipment parameters. DLR describes the multizone TEASER--AixLib network and the oemof optimization component. The next shared outputs are LLEC temperature, return-temperature, or optimized heat-supply time series, depending on each contribution's task.

%% file: tables/temperature_summary.tex
\begin{table}[htbp]
%\begin{adjustwidth}{-0.5in}{0in}
\centering
\small
\caption{Experiment 3 errors recalculated from the submitted room-temperature exports. All errors are in kelvin. Each row retains the submitted room coverage, initialization, and time range described in the ``\nameref{sec:evaluation}'' section.}
\label{tab:temperature_results}
\begin{tabularx}{\linewidth}{X r r r r r}
\toprule
Application & Rooms & \shortstack{Mean room\\RMSE} & \shortstack{Median room\\RMSE} & \shortstack{Pooled\\RMSE} & \shortstack{Mean room\\MAE} \\
\midrule
AMIP 3R3C & 21 & 0.119 & 0.066 & 0.187 & 0.098 \\
AMIP subspace & 21 & 0.082 & 0.066 & 0.095 & 0.069 \\
MLP continuous & 24 & 0.215 & 0.168 & 0.278 & 0.188 \\
MLP, 12-h restarts & 24 & 0.124 & 0.088 & 0.160 & 0.102 \\
\bottomrule
\end{tabularx}
%\end{adjustwidth}
\end{table}

%% file: sections/06_discussion.tex
\begin{comment}

Interpret results: accuracy vs complexity, interpretability, calibration cost, transferability.

Provide guidance: which paradigm suits which use-case (design, control, digital twin, forecasting).

Provide guidance: which model suits at which stage of construction/building.
\end{comment}

\section{Discussion}
\label{sec:discussion}

\subsection{Models for different tasks}

The study brings models for different purposes to the same experimental buildings. Geometry-based workflows describe building construction. Identified models map measured inputs to room temperature. HiSim connects an archetype to household equipment and control, while oemof uses building inertia in an operational optimization problem. The MCBF gives them a common temperature target and separate tasks for heating optimization and water-side dynamics.

The methods use different parts of the data. Geometry, construction, and topology define physical parameters and spatial relationships. Temperature and heat-flow series provide identification targets and dynamic excitation. Weather and opening records describe external forcing and shading. The KIT SDM study shows how changing weather input affects annual energy totals with the building model held fixed.

\subsection{Room-level prediction and measurement updates}

The AMIP results show that models with few states reproduce the measured winter trajectories with low error in many rooms. Subspace gives a lower mean error across the submitted test rooms, while 3R3C performs better in several rooms. The large 3R3C error in B3\_R5 and the reversed outcome in B1\_K show why individual trajectories need examination alongside the overall score. These rooms are candidates for checking heat-input mapping, floor storage, solar gains, and neighboring-room exchange.

Restarting the MLP from measured temperature history every 12~h reduces mean room error by about 42\% relative to continuous simulation. The two modes use different state information: one receives periodic measurements, while the other propagates predictions through the experiment.

The neural network study includes the C2 corridors, while AMIP evaluates rooms with directly assigned heat input. Physical multizone models explicitly represent neighboring-zone heat transfer, construction, and heating circuits. Their measured-input simulations will allow these mechanisms to be examined in the joint analysis.

\subsection{Model detail and implementation effort}

RoomFlexLib, EnergyPlus, and TEASER--AixLib require geometry, construction, and system mapping. AMIP requires a room model structure and parameter identification. Neural networks require input preparation, temporal validation, architecture selection, and training. Archetype methods replace much of the individual construction description with a typology selection.

The current results cover short winter temperature records, a weather sensitivity case, and a controlled archetype simulation. Quantifying implementation effort requires comparable records of modeling hours, execution time, and calibration cost. Physical models also provide outputs for surfaces, storage, interzonal exchange, and heating circuits. Return-temperature measurements offer an additional test of their water-side representation.

%% file: sections/07_limitations_future_work.tex
\begin{comment}
\section{Limitations and Future Work}
Limitations: number of buildings, experiment diversity, sensor uncertainty, generalization...

Future work: more buildings, longer periods, hybrid models...
\end{comment}

\section{Next steps in the joint study}
\label{sec:next_steps}

The common evaluation will fix time intervals, the 15-min sample convention, room mapping, and initialization history. Each model's export will include its initial state or initialization method and exact driving signals. Continuous simulation and periodically updated prediction will have separate result tables. Building-level comparisons will use the same room areas and temperature weights.

AMIP will document the initial-state procedure and export measured heating inputs. The neural network package will add the actual input-channel list and the modules used for data loading and forecasting. HiSim will add an experiment-driven case using common weather and measured heat supply.

KIT ESA will extend the reported unoptimized ten-zone B1 Experiment 1 run to documented calibration and Experiment 3 output, with results copied into the paper project. KIT SDM will validate single and multizone models. The DLR multizone model will use the same experimental supply conditions. The oemof case will document the optimization objective, temperature constraints, price series, heating schedule, and energy total for the supplementary demand task.

With these outputs and fixed test data, the study can examine how the length of training records and the range of operating conditions affect performance. Changing one physical mechanism at a time will test neighboring-room exchange, shading, floor storage, and explicit water circuits. Room errors, return temperatures, and implementation costs will relate the added detail to each intended use. Experiments 4 and 5 provide further operating records beyond the current development and test periods.

%% file: sections/08_conclusions.tex
\section{Conclusions}
\label{sec:conclusions}

% (Summarize contributions and key findings.)

% (End with actionable takeaway for researchers.)

The joint study has established common experimental data provided by the Energy Lab infrastructure at KIT and modeling tasks. KIT AMIP has paired 3R3C and subspace models with 21-room temperature outputs. FZJ ICE-1 has compared neural network configurations across 24 rooms and exported continuous and 12-h MLP predictions. Annual HiSim archetype simulations and B1 temperature comparisons come from FZJ ICE-2, while KIT SDM quantifies annual energy differences from weather selection. KIT ESA, and DLR contribute physical model generation, detailed heat balances and equipment, multizone reduced-order dynamics, and energy system optimization.

AMIP model performance varies by room despite shared state dimension and selected inputs. Updating the MLP with measured temperature history every 12~h reduces mean room error from 0.215 to 0.124~K in the submitted exports. In the KIT SDM case, changing the weather file changes annual heating demand by 627.9~kWh across three runs. Model assessment therefore needs to account for spatial detail, state information, and boundary data.

The next step is a common measured-input temperature evaluation with documented initialization and physical-model outputs. Combining the room prediction studies with building and heating-system models will allow the benefit and cost of additional model detail to be evaluated.